\documentclass[
    prl,
    reprint,
    superscriptaddress,
    amsmath,
    amssymb
]{revtex4-2}

\usepackage{graphicx}
\usepackage{dcolumn}
\usepackage{bm}
\usepackage{xcolor}
\usepackage{tikz}
\usepackage{tabularx}
\usepackage{booktabs}
\usepackage{array}
\usepackage{mathtools}
\usepackage[switch,modulo]{lineno}

\begin{document}


\preprint{APS/123-QED}

\title{
Dark matter search over a 1 GHz band with a continuously tuned high-$Q$ superconducting cavity\\
}
%

\author{D.~Maiello}\email{dora.maiello@phd.unipd.it} \affiliation{Dipartimento di Fisica e Astronomia, 35131 Padova, Italy}\affiliation{INFN, Sezione di Padova, 35131 Padova, Italy}
\author{D.~Ahn} \affiliation{INFN, Sezione di Padova, 35131 Padova, Italy}
\author{C.~Braggio} \email{caterina.braggio@unipd.it}\affiliation{Dipartimento di Fisica e Astronomia, 35131 Padova, Italy}\affiliation{INFN, Sezione di Padova, 35131 Padova, Italy} 
\author{G.~Carugno} \affiliation{INFN, Sezione di Padova, 35131 Padova, Italy}
\author{R.~Di Vora} \affiliation{INFN, Laboratori Nazionali di Legnaro, 35020 Legnaro, Padova, Italy}
\author{A.~Ortolan} \affiliation{INFN, Laboratori Nazionali di Legnaro, 35020 Legnaro, Padova, Italy}
\author{G.~Sardo Infirri} \affiliation{Dipartimento di Fisica e Astronomia, 35131 Padova, Italy}\affiliation{INFN, Sezione di Padova, 35131 Padova, Italy}
\author{G.~Ruoso}\email{giuseppe.ruoso@lnl.infn.it} \affiliation{INFN, Laboratori Nazionali di Legnaro, 35020 Legnaro, Padova, Italy}

\begin{abstract}

We report a dark-photon dark-matter search using a continuously tunable, Nb$_3$Sn-coated superconducting microwave cavity. The cavity maintains an intrinsic quality factor $Q_0 \geq 10^6$  while tuning from $7.74$ to $8.75\,\mathrm{GHz}$, corresponding to dark-photon masses of $32.0-36.2\,\mu$eV. We track the cavity resonance in real time by injecting broadband noise during mechanical tuning-by-opening and scan a total bandwidth of 1 GHz over a 42-day campaign. 
No dark-matter candidate was observed, and we derived 95\% confidence-level constraints on the kinetic mixing between dark photons and ordinary photons, for both the fixed and the random polarization scenario, reaching  a mean sensitivity of $\varepsilon_\mathrm{fix}\sim8.7\times10^{-13}$ and $\varepsilon_\mathrm{rand}\sim2.1\times10^{-13}$, respectively.
\end{abstract}

\maketitle

\paragraph{Introduction.}
The nature of dark matter (DM) is, to this day, still unknown~\cite{Bertone2018}.
A widely accepted hypothesis is that DM consists of massive bosonic particles beyond the Standard Model, moving at non-relativistic velocities, with a local Galactic density~\cite{Read2014} of \mbox{$\rho_{\mathrm{DM}} \approx 0.45\,\mathrm{GeV/cm^3}$}.

Among these, well-motivated candidates are the QCD axion and its generalization, axion-like particles (ALPs), pseudoscalars that can convert to real photons in the presence of a magnetic field~\cite{Sikivie1983, Sikivie:1984}.
Another viable candidate is the dark photon (DPDM), the gauge boson of a new $U(1)$ symmetry added as an extension of the Standard Model (SM). Through kinetic mixing $\varepsilon$ with the SM photon, the DPDM provides a minimal portal between the dark and visible sectors and can constitute all of the DM for sufficiently small mixing~\cite{Handbook}. Both axions and DPDM behave as wave-like DM owing to their large occupation numbers, and both can convert into SM photons. The experimental techniques for their direct detection are therefore similar.

Following the original idea by Sikivie~\cite{Sikivie1983, Sikivie:1984}, wave-like DM is searched for with high-quality-factor microwave resonant cavities. Because the DM frequency is unknown, resonant searches must scan across frequency. The scan rate~\cite{Kim:2020, Ahn:2026} determines how quickly a haloscope can cover a given DM mass range at a given sensitivity:
    $\frac{df}{dt} \propto V_\mathrm{eff}^2\,Q_\mathrm{L}\,T_\mathrm{sys}^{-2}.$
Here, $V_\mathrm{eff}$ is the effective volume, defined as the cavity volume weighted by the overlap of the mode with the source DM field \cite{Cervantes:2024}, $Q_\mathrm{L}$ is the loaded quality factor, and $T_\mathrm{sys}$ is the system noise temperature. 

Receiver advances, from quantum-limited parametric amplification\,\cite{Brubaker2017, ADMX:2020, CAPP2023, DiVora2023} to squeezed-state readout and microwave photon counting have recently improved sensitivity and scan speed. Squeezing has doubled the scan rate in an axion search\,\cite{Malnou2019, Backes2021}, while a photon counting haloscope has demonstrated a factor-of-20 speed enhancement over quantum-limited linear amplification\,\cite{Braggio:2025}.

A complementary lever is the resonator itself: a higher $Q_\mathrm{L}$ directly improves the scan rate. Superconducting cavities offer much higher quality factors than copper ones~\cite{Cervantes:2024, SHANHE:2024}, but this advantage matters only if the high $Q$ is retained over a broad tuning range.

In Ref.\,\cite{Maiello:2026}, we demonstrated continuous tuning over more than $1$\,GHz while maintaining $Q_0 \geq 10^6$ in a superconducting Nb$_3$Sn cavity.
In this Letter, we use this cavity to perform a DPDM search over a 1-GHz frequency range.
We also implement a practical continuous-scan scheme that uses injected broadband noise to track the cavity response in real time, making conventional stop-and-characterize cycles unnecessary for wide-range scans.
This method provides a practical route toward wide-band experiments with high-$Q$ cavities, including REBCO-based cavities~\cite{Ahn:2022, Ahyoune2025} able to operate in multi-tesla magnetic fields, which are needed to reach QCD axion sensitivity in a reasonable amount of time.

\paragraph{Experimental apparatus.}
The apparatus employs a Nb$_3$Sn-coated cavity\,\cite{Posen:2023}, machined from two blocks of niobium and it consists of two separable halves, each with a cigar-shaped inner volume and two lateral plates\,\cite{Maiello:2026}.
Frequency tuning is achieved with the tuning-by-opening technique: translation of one half, with respect to the other, increases the gap between them and shifts the resonance to lower frequencies, enabling continuous tuning of TM$_{010}$ mode the from $7.7$ to $9.0\,\mathrm{GHz}$.

The cavity is installed in a dilution refrigerator (DR). The fixed half is mounted on an L-shaped copper bracket, while the movable half on a sliding cart connected to a second copper support, both thermalized to the mixing chamber plate. Flexible copper braids ensure the thermal contact of the movable half, which temperature is monitored by a cryogenic sensor.

A fiberglass rod with a threaded end, driven by a room-temperature rotary stage, actuates a bell crank that converts the vertical translation of the rod into horizontal motion of the movable half. Rotating the stage changes the gap and produces a linear shift of the TM$_{010}$ resonance frequency; the minimum step angle of $5.8\,\mu\mathrm{rad}$ corresponds to a shift of $\sim20\,\mathrm{Hz}$.

The intrinsic unloaded quality factor $Q_0$, measured with the ring-down technique, exceeds $Q_{\mathrm{DM}}\sim10^6$, the quality factor of the wave-like DM distribution~\cite{Turner:1990}, over the full explored frequency range~\cite{Maiello:2026}.

The minimum temperature reached with the DR was 40\,mK, not affected by the operation of the tuning mechanism. To simplify operation and reduce costs, the month-long data taking campaign has been performed at a temperature of 3.0\,K. The cryogenic architecture of the DR allows a reduction of pulse-tube related vibrations compared to the demonstrator setup of Ref.~\cite{Maiello:2026}. Residual pulse-tube vibrations coupled to the resonator, at frequencies of $\mathcal{O}(1\,\mathrm{kHz})$ or lower, remain below the minimum cavity linewidth $\Gamma\sim5\,\mathrm{kHz}$, but still broaden the resonance. This broadening reduces the loaded quality factor to an effective value of \mbox{$Q^\mathrm{eff}_\mathrm{L} \simeq 0.7\,Q_\mathrm{L}$}. Here $Q_\mathrm{L}$ is measured with the pulse tube switched off, while $Q^\mathrm{eff}_\mathrm{L}$ is measured under standard operating conditions and is used throughout the analysis.

\begin{figure}[ht]
    \centering
    \includegraphics[width=0.8\linewidth]{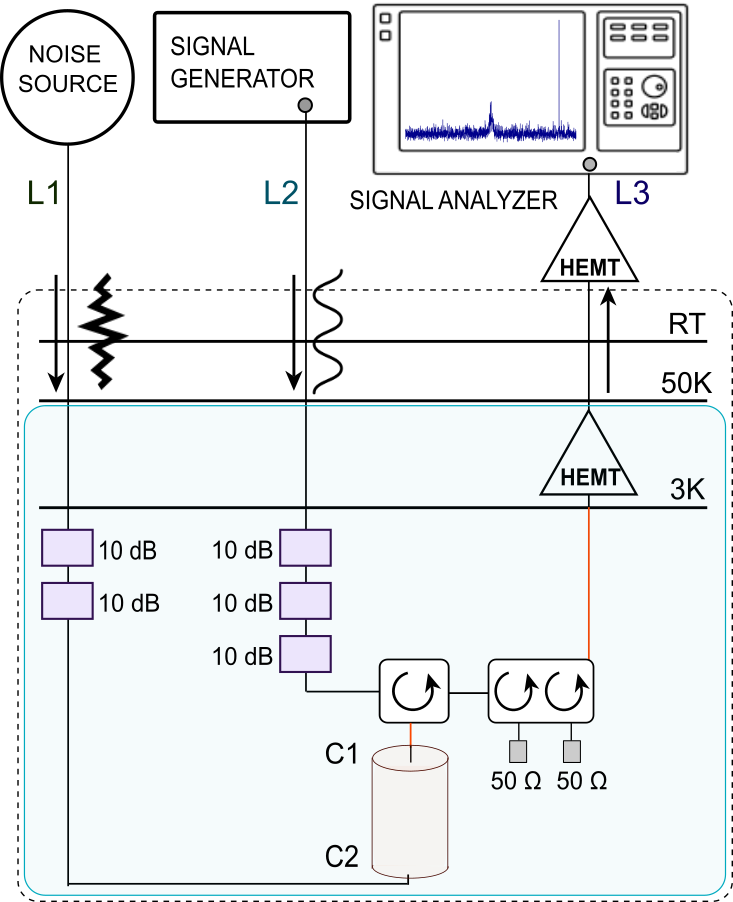}
    \caption{Schematic of the experimental apparatus in the dilution refrigerator. The tunable superconducting cavity has two coupling probes, C1 and C2. Line L1 injects broadband noise into the cavity during data taking. Line L2 delivers a monochromatic reference tone from a signal generator, reflected at C1 and routed by the circulators to the readout line. Line L3 is the readout chain, with a cryogenic amplifier at the $3\,\mathrm{K}$ stage and a room-temperature amplifier outside the cryostat; the output signals are acquired with a signal analyzer.}
    \label{fig:1}
\end{figure}

The apparatus features three RF lines for gain measurements, cavity characterization, and signal readout (see Fig.~\ref{fig:1}).
The cavity has two wire coupling probes: C1, on the top side, with \mbox{$\beta_1\sim1$}, and C2, on the bottom side, weakly coupled with \mbox{$\beta_2\simeq0.01$}. A circulator routes the signal from C1 to line L3, whose amplification chain consists of two high-electron-mobility transistor (HEMT) amplifiers, one on the $3.0\,\mathrm{K}$ plate and one at room temperature.
\paragraph{Search Procedure.}
Before the DPDM search, we measured the frequency dependence of the coupling coefficient $\beta_1$ and mapped the cavity mode structure over the full tuning range. $\beta_1$ was obtained every $5\,\mathrm{MHz}$ by fitting the reflection coefficient measured with a vector network analyzer (VNA) connected to lines L2 and L3.
Despite the change in the mode structure caused by the opening of the cavity, $\beta_1$ remains close to the chosen value of 1 over most of the range. Only between $8.35$ and $8.67\,\mathrm{GHz}$ it decreases, reaching a minimum of 0.5 at $8.55\,\mathrm{GHz}$.

\begin{figure}[ht]
    \centering
    \includegraphics[width=\linewidth]{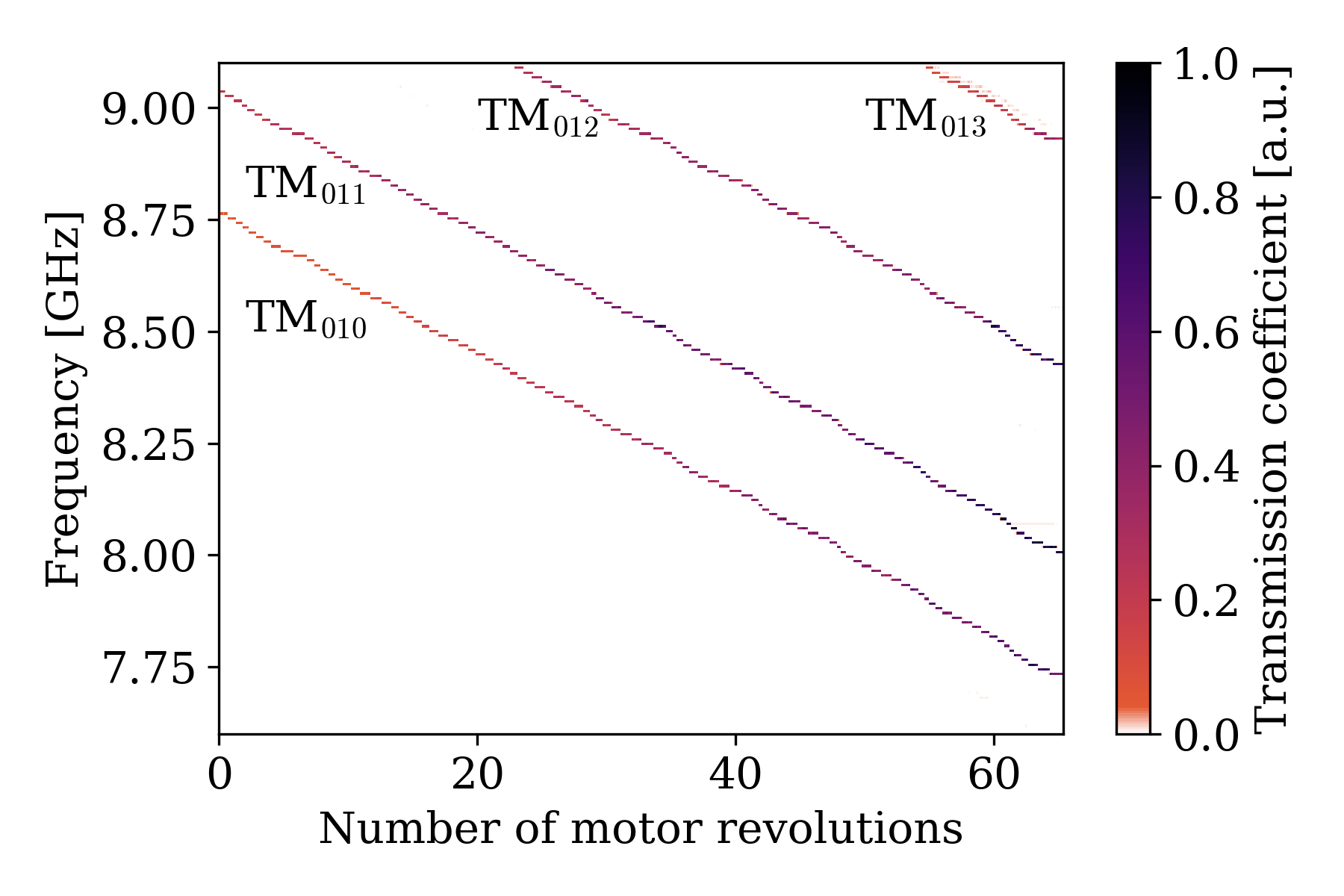}
    \caption{Mode map of the lowest-frequency modes: the search mode TM$_{010}$ and the higher-order TM modes. No mode crossings are observed. This modal map was accomplished in $2.6\,\mathrm{h}$ at a motor velocity of $v=10{,}000\,\mathrm{steps/s}$.}
    \label{fig:3}
\end{figure}

Figure~\ref{fig:3} shows the evolution of the lowest-frequency TM modes, measured via the L1-L3 transmission, where no mode crossings are observed. 

The search is performed by continuously tuning the cavity resonance across the available frequency range. The data-taking campaign lasted 42 days, with a duty cycle of $74\%$.
Data were acquired from $7.7418$ to $8.7456\,\mathrm{GHz}$ by decreasing the cavity resonance frequency $f_{\mathrm{c}}$ at a constant motor speed of $v\sim10\,\mathrm{steps/s}$, yielding a scan rate of $23.9\,\mathrm{MHz\,day^{-1}}$.

We adopt a continuous-scanning strategy instead of the conventional step-by-step approach, because of the large tuning range combined with the narrow cavity linewidth, which ranges from about $5$ to $35\,\mathrm{kHz}$.
A stepped acquisition is incompatible with the mechanical behavior of the tuning system. Starting the motion requires overcoming static friction between the sliding cart and the guide, as well as within the transmission mechanism. Moreover, after the actuator is stopped, the cavity continues to move by up to $\sim100\,\mathrm{kHz}$, well above its linewidth, before reaching equilibrium. Reproducible positioning of the resonance at discrete frequencies is therefore impractical, and the resonance is instead continuously tuned and tracked in real time.

Tracking relies on white noise injected through line L1, with a power level set to give a signal-to-noise ratio of about 1.5, increasing the measurement time by about $23\%$. The resulting scan rate is nevertheless comparable to that of a step-by-step approach, which loses about $20\%$ of the total time to cavity characterization at each step for $Q\sim 10^6$.
Continuous tuning avoids these repeated steps and the hysteresis-related complications that would arise during stop-and-go operation. 

During scanning, the resonance frequency varies linearly with time, but friction in the translation mechanism occasionally produces frequency jumps going from $\mathcal{O}(10\,\mathrm{kHz})$ up to $\sim 1\,\mathrm{MHz}$. Most of the resulting gaps are recovered through dedicated rescans, and the search presented in this Letter covers $94\%$ of the total frequency range.

The gain $G_\mathrm{A}$ of the amplification chain and the system noise temperature are measured about every $24\,\mathrm{h}$ from the transmission coefficients of the connected lines L1 and L3, L2 and L3, and L2 and L1. $G_\mathrm{A}$ is determined by solving a system of three equations~\cite{TWPA:2022}. It shows no significant frequency dependence, with an average of $68.6\,\mathrm{dB}$ and a relative standard deviation of about $15\%$. The average system noise temperature is $(14\pm 2)\,\mathrm{K}$.
To monitor temporal variations of $G_\mathrm{A}$, a monochromatic reference tone about $100\,\mathrm{kHz}$ above the cavity resonance is injected through line L2 and used for power normalization.

The signal at the output of line L3 is acquired with a signal analyzer. A single measurement $S^i(f)$ is the average power spectrum of 20 consecutive fast Fourier transforms (FFTs), which span $300\,\mathrm{kHz}$ around the resonance with a resolution of $100\,\mathrm{Hz}$. Each $S^i(f)$, acquired in $0.7\,\mathrm{s}$, is stored for offline analysis.
Since the resonance changes continuously, the acquisition window is recentered whenever $|f_{\mathrm{center}}-f_{\mathrm{c}}| > 80\,\mathrm{kHz}$, with $f_{\mathrm{c}}$ computed as the centroid of the spectrum.

\paragraph{Data Analysis.}
During the campaign, the cavity quality factor, the probe coupling, and the gain of the detection chain vary with the cavity geometry. To keep the signal-to-noise ratio approximately constant, the injected noise power is periodically adjusted. A base dataset of the analysis is a homogeneous set of data collected between two consecutive noise-power adjustments. We detail now the analysis for a single base dataset.

Each stored $S^i(f)$ is fitted with a Lorentzian to extract resonance frequency $f^i_{\mathrm{c}}$, linewidth $\Gamma^i$, and spectral amplitude $A^i$. Amplitudes are normalized to the reference peak to correct for gain variations.

Consecutive spectra whose resonance frequencies differ by less than $\Gamma/10$ are grouped and averaged to improve the signal-to-noise ratio, while preserving the cavity response. The number $N$ of spectra in each average $S_{\mathrm{avg}}^j(f)$ depends on the tuning velocity and ranges from 1 to about 50, the largest values occurring when the tuning mechanism remains stationary for $\mathcal{O}(1\,\mathrm{min})$ because of friction. Each $S_{\mathrm{avg}}^j(f)$ is fitted with a Lorentzian to extract $f^j_\mathrm{c,\,avg}$, $\Gamma^j_\mathrm{avg}$, and $A^j_\mathrm{avg}$.

The frequency range is then divided into analysis bins of variable width, indexed by $k$. The first bin, $k=0$, is centered at $f^{0}=f^{j=0}_\mathrm{c,\,avg}$, the highest resonance frequency in the base dataset, where $j$ indexes the averaged spectra. Its width is $W^{0} = \frac{1}{2}\max\{\Gamma^{0}_\mathrm{avg}, \Gamma^{0}_\mathrm{DM}\}$, where $\Gamma^0_\mathrm{DM} = f^0/Q_\mathrm{DM}$ is the linewidth of the DM distribution. The next bin is centered at $f^{k+1}$, the value of $f^j_\mathrm{c,\,avg}$ closest to $f^k - W^k$. The procedure is repeated, determining $f^k$ and $W^k$ at each step, until the full frequency range of the base dataset is covered.

\begin{figure}[ht]
    \centering
    \includegraphics[width=\linewidth]{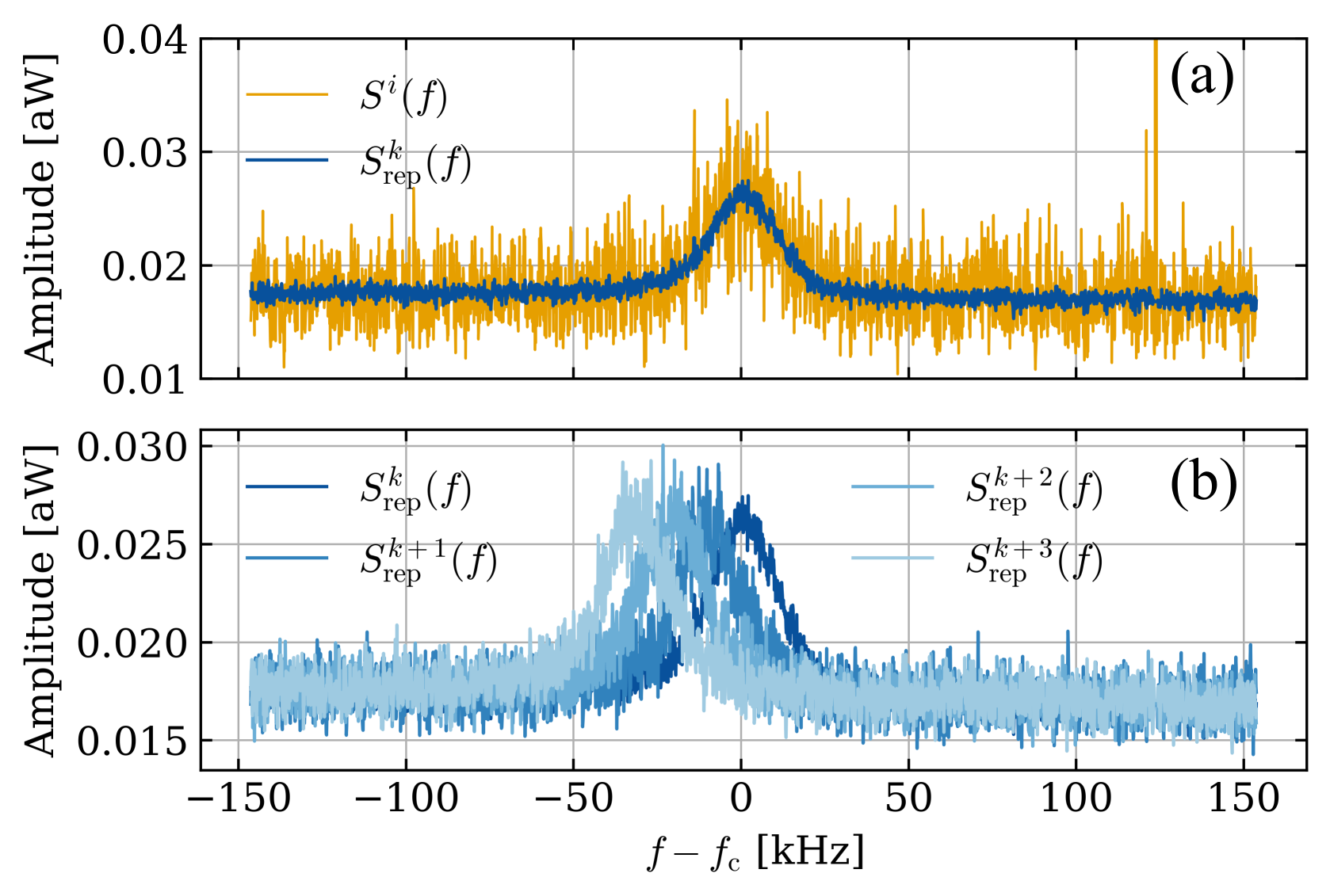}
    \caption{(a) Spectrum $S^i(f)$ (orange) acquired with the signal analyzer, average of 20 FFTs, obtained with a span of $300\,\mathrm{kHz}$ and a resolution bandwidth of $100\,\mathrm{Hz}$. The spectrum contains both the injected white noise, filtered by the cavity, and the reference tone. The corresponding $S^k_\mathrm{rep}$ (dark blue) is obtained by averaging $N=27$ spectra $S^i(f)$. (b) Four consecutive representative spectra, separated by $W^k$, obtained by averaging $N=27, 7, 9, 9$ spectra, from right to left.  As expected, the noise decreases with increasing $N$.}
    \label{fig:rep}
\end{figure}

\begin{figure}[ht]
    \centering
    \includegraphics[width=\linewidth]{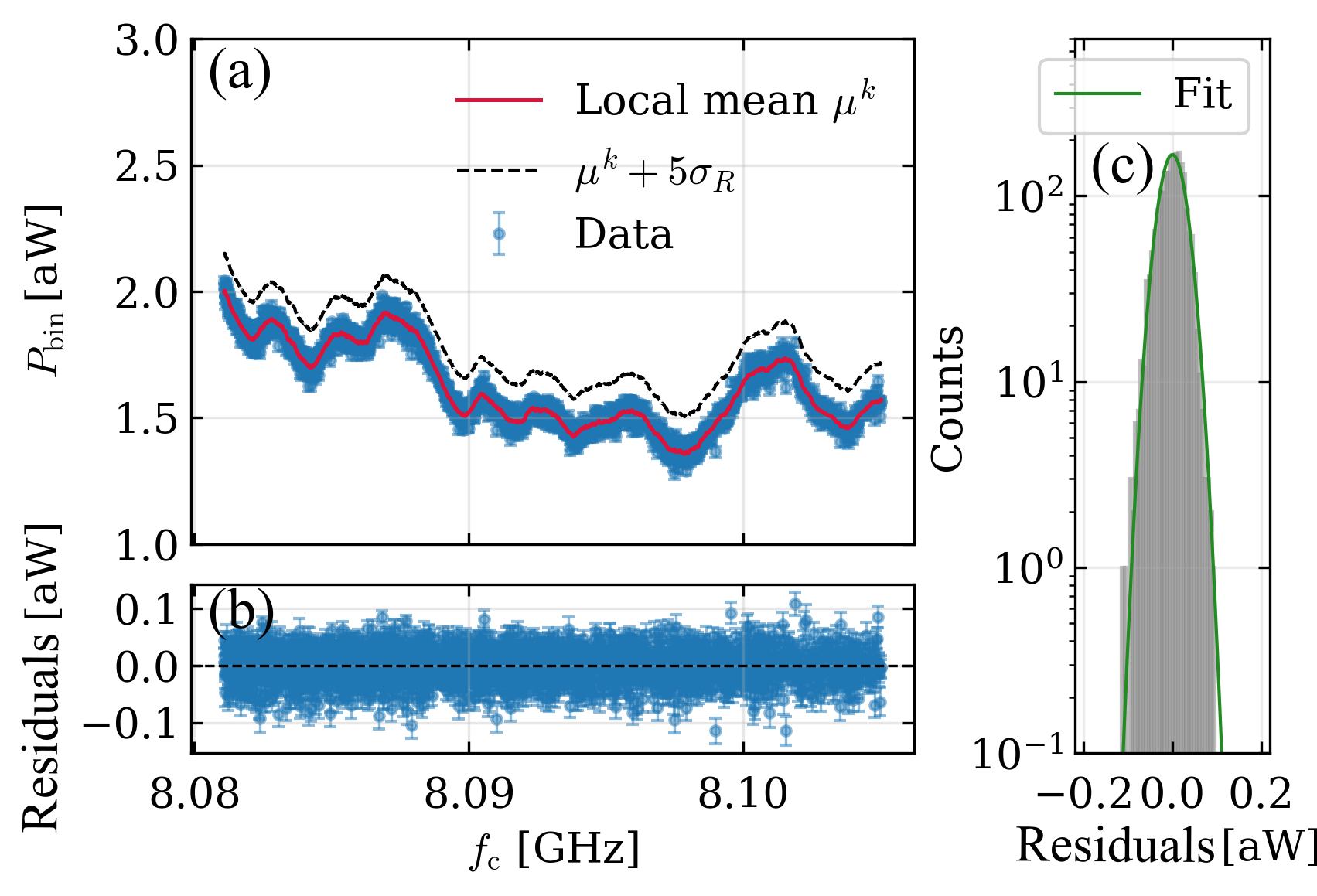}
    \caption{Analysis of a $10\,\mathrm{h}$ long base dataset. (a) Power at the output of antenna C1, $P^k_{\mathrm{bin}}$, as a function of frequency (light blue), the local mean $\mu^k$ computed from $2M=24$ neighboring bins (red), and the corresponding $5\,\sigma_\mathrm{R}$ candidate threshold (dashed black). The drifts of $\mu^k$ are probably due to small changes of the cavity quality factor and probe coupling induced by the change of cavity geometry during tuning.
    (b) Residuals obtained by subtracting the local mean from the power. (c) Distribution of the residuals with a Gaussian fit (green), with $\sigma_\mathrm{R}=3\times 10^{-20}\,\mathrm{W}$.}
    \label{fig:Pbin}
\end{figure}

For each bin, we identify the averaged spectra $S^j_\mathrm{avg}(f)$ whose resonance frequency $f^j_\mathrm{c,\,avg}$ lies within the bin. If there is more than one, we select as representative the j-spectrum obtained from the largest number $N$ of individual acquisitions, $S_{\mathrm{rep}}^k(f)=S_{\mathrm{avg}}^j(f)$, with $A_{\mathrm{rep}}^k=A_{\mathrm{avg}}^j$ and $\Gamma_{\mathrm{rep}}^k=\Gamma_{\mathrm{avg}}^j$. The power assigned to the $k$-th bin, referred at the output of antenna C1, is:
\begin{equation}
\begin{aligned}
    P^k_{\mathrm{bin}} ={}& \frac{1}{G_\mathrm{A}}\int_{f^k-W^k/2}^{f^k+W^k/2} A _{\mathrm{rep}}^k\frac{(\Gamma_{\mathrm{rep}}^k/2)^2}
{(f-f^k)^2+(\Gamma_{\mathrm{rep}}^k/2)^2}\,df =\\
&
= \frac{1}{G_\mathrm{A}} A_{\mathrm{rep}}^k\Gamma_{\mathrm{rep}}^k\mathrm{arctan}\bigg(\frac{W^k}{\Gamma_{\mathrm{rep}}^k}\bigg)
\end{aligned}
\end{equation}
Figure~\ref{fig:rep} shows an individual spectrum $S^i(f)$ and four consecutive representative spectra $S^k_\mathrm{rep}(f)$, whose resonance frequencies are separated by $W^k$.
Once $P^k_\mathrm{bin}$ is assigned to each bin, we compute the local mean $\mu^k$ of the $k$-th bin as the average of $2M$ neighboring bins, excluding the bin under consideration:
\begin{equation}
    \mu^k = \frac{1}{2M}\,\sum_{\substack{n=k-M \\ n\neq k}}^{k+M} P^n_\mathrm{bin}.
\end{equation}
The optimal $M$, the number of neighboring bins on each side of bin $k$, is the one that minimizes the standard deviation of the residuals \mbox{$R^k(M) = P^k_\mathrm{bin} - \mu^k(M)$}. Across the base datasets, the optimal value lies in the range $M\sim3-30$. An example of an analyzed dataset is shown in Fig.~\ref{fig:Pbin}.
The residuals follow a Gaussian distribution, confirming the expected statistical behavior.

Candidate DM signals are identified as local excesses of power, by comparing each bin power with its local baseline. A bin is flagged as a candidate when
\begin{equation}
    P^k_{\mathrm{bin}} > \mu^k + 5\sigma_\mathrm{R},
\end{equation}
where $\sigma_\mathrm{R}$ is the standard deviation of the residuals for the optimal $M$ of the base dataset. Its values, for the different base datasets, range from \mbox{$1.3\times 10^{-20}$} to \mbox{$1.7\times 10^{-19}\,\mathrm{W}$}. If no candidate is found, a $95\%$ confidence-level upper limit is set on the excess power.

To convert this limit into an upper limit on the kinetic mixing $\varepsilon$, we introduce the dimensionless factor $F^k_{\mathrm{DM}}$, the overlap between the normalized DM spectrum, $S^k_\mathrm{DM}(f)$, and the cavity response $T^k(f)$. Modeling with a Lorentzian centered at the bin frequency the DM distribution, the fraction of the DM signal power detected in the bin is
\begin{equation}
\begin{aligned}
F^k_{\mathrm{DM}}
&=\int_{f^k-W^k/2}^{f^k+W^k/2}
S^k_{\mathrm{DM}}(f)\,T^k(f)\,df,
\end{aligned}
\label{eq:FDM_bin_def}
\end{equation}
where
\begin{equation}
S^k_{\mathrm{DM}}(f)=
\frac{1}{\pi}
\frac{\Gamma^k_{\mathrm{DM}}/2}
{(f-f^k)^2+(\Gamma^k_{\mathrm{DM}}/2)^2},
\end{equation}
and
\begin{equation}
T^k(f)=
\frac{(\Gamma^k_\mathrm{rep}/2)^2}
{(f-f^k)^2+(\Gamma^k_\mathrm{rep}/2)^2},
\end{equation}
Evaluating the integral gives
\begin{equation}
\begin{aligned}
F_{\mathrm{DM}}^k
={}&
\frac{(\Gamma_{\mathrm{rep}}^k)^2}
{(\Gamma_{\mathrm{rep}}^k)^2-(\Gamma_{\mathrm{DM}}^k)^2}
\\
&\times
\frac{2}{\pi}
\left[
\arctan\left(\frac{W^k}{\Gamma_{\mathrm{DM}}^k}\right)
-
\frac{\Gamma_{\mathrm{DM}}^k}{\Gamma_{\mathrm{rep}}^k}
\arctan\left(\frac{W^k}{\Gamma_{\mathrm{rep}}^k}\right)
\right].
\end{aligned}
\end{equation}

The expected DM signal power in the bin is \mbox{\(P^k_{\mathrm{DM,bin}}=\varepsilon^2P_0F^k_{\mathrm{DM}}\)}, with
\begin{equation}
P_0=m_\mathrm{DM}\,\rho_\mathrm{DM}
\cos^2\theta\,
V_{\mathrm{eff}}\,
\frac{\beta_1}{1+\beta_1}\,
Q^\mathrm{eff}_\mathrm{L}.
\label{eq:P0}
\end{equation}
Here $m_{\mathrm{DM}}$ is the DPDM mass, related to the frequency by $m_{\mathrm{DM}}\,c^2=h f_{\mathrm{DM}}$, with $f_{\mathrm{DM}}\coloneqq f^k$. The local DM density is denoted by $\rho_{\mathrm{DM}}$, and $\cos^2\theta$ is the average squared projection of the dark photon polarization onto the $z$ axis of the experiment. For randomly oriented polarizations, $\cos^2\theta = 1/3$, whereas $\cos^2\theta \sim 0.019$ in the fixed-polarization scenario~\cite{Handbook}. The effective mode volume $V_{\mathrm{eff}}(f)$ is calculated from dedicated simulations~\cite{Maiello:2026}. 

\begin{figure*}[t]
    \centering
    \includegraphics[width=\textwidth]{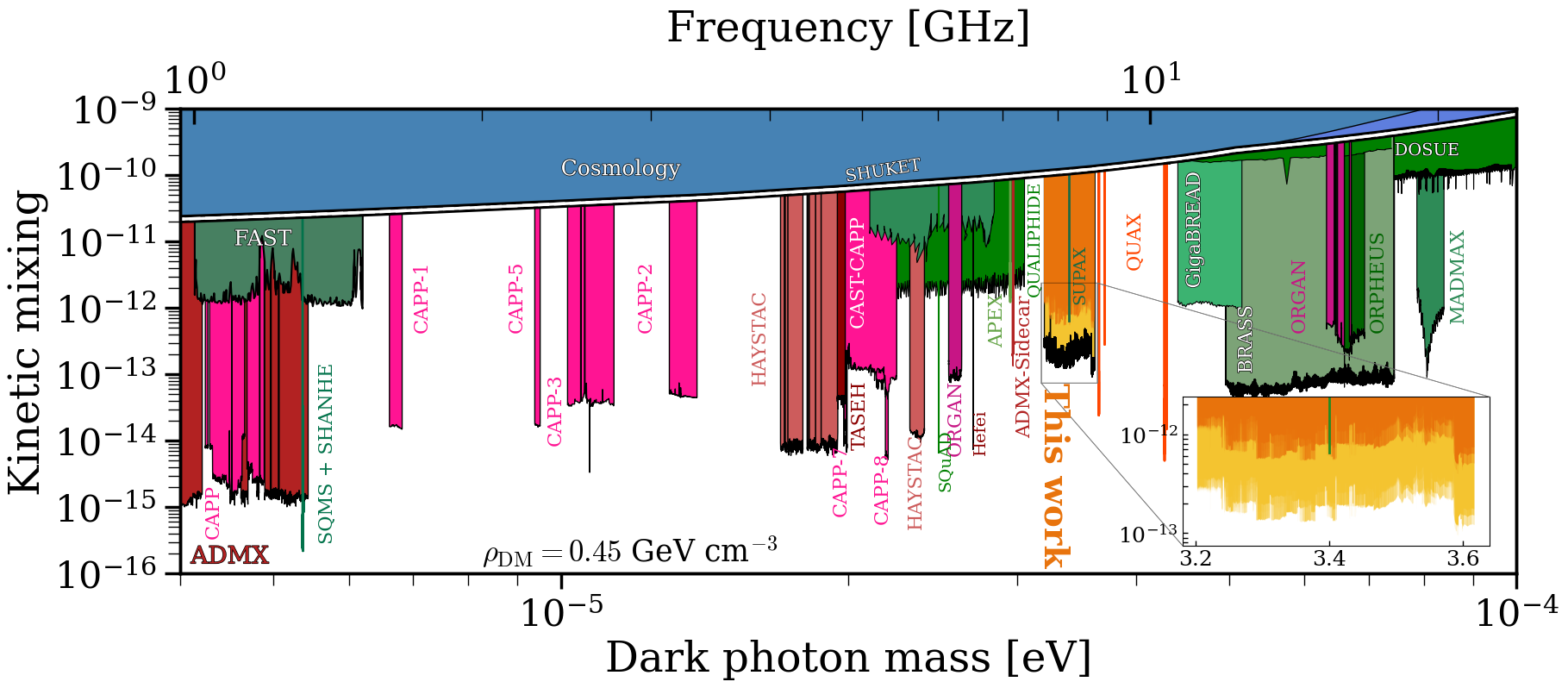}
    \caption{Exclusion limits on the dark photon kinetic mixing $\varepsilon$ as a function of the
    DPDM mass (bottom axis) and frequency (top axis) for the random (yellow) and fixed (orange) polarization scenarios.
    The new results presented in this work exclude kinetic mixing values
    above $\varepsilon \sim 8.7\times 10^{-13}$ at $95\%$ confidence level over the frequency range $7.74 - 8.75\,\mathrm{GHz}$, corresponding to a dark photon mass range of
    about $3.2-3.6\times10^{-5}\,\mathrm{eV}$.
    The other haloscope limits are from FAST~\cite{FAST}, SHUKET\cite{SHUKET}, ADMX~\cite{ADMX:2010, ADMX:2018, ADMX:2020, ADMX:2021, ADMX:2025, ADMX:2025_1, ADMX-Sidecar}, BRASS\cite{BRASS}, CAPP~\cite{CAPP2020, CAPP2020_1, CAPP:2021, CAPP2022, CAPP2023, CAPP2023_1, CAPP:2023_2, CAPP2024, CAPP2024_1}, HAYSTAC~\cite{Brubaker2017, Haystac2018, Backes2021, Haystac2023,  HAYSTAC:2025}, SQMS\cite{Cervantes:2024}, SHANHE~\cite{SHANHE:2024}, TASEH~\cite{TASEH:2022}, ORGAN~\cite{ORGAN2022, ORGAN:2024}, APEX~\cite{Apex:2024}, QUALIPHIDE~\cite{QUALI:2023}, SUPAX~\cite{SUPAX:2023}, QUAX~\cite{Alesini:2019, QUAX2021, QUAX2022, DiVora2023, Infirri:2025}, GigaBREAD~\cite{BREAD:2024}, ORPHEUS~\cite{ADMX-Orpheus:2022}, MADMAX~\cite{MADMAX:2025}, DOSUE~\cite{DOSUE:2023, DOSUE:2024}.
    All limits assume a local dark matter density of
    $\rho_{\rm DM} = 0.45\,\mathrm{GeV\,cm^{-3}}$ and are taken from Ref.~\cite{Handbook}.}
    \label{fig:chi}
\end{figure*}

After analyzing all 90 base datasets, no DPDM candidate was found. Figure~\ref{fig:chi} shows the resulting limit on the kinetic mixing, computed for all analysis bins as:
\begin{equation}
\varepsilon^k_{\mathrm{lim}}
=\sqrt{\frac{P^k_{\mathrm{lim}}}
{P_0\,F^k_{\mathrm{DM}}}},
\label{eq:epsilon_limit}
\end{equation}
where $P^k_\mathrm{lim}$ is the minimum DM signal power that would be detected with $95\%$ probability, given the $5\sigma_\mathrm{R}$ detection threshold.

\paragraph{Conclusions.}

We searched for dark-photon dark-matter between $7.74$ and $8.75\,\mathrm{GHz}$ using a continuously tuned, Nb$_3$Sn-coated superconducting microwave cavity.

The tuning-by-opening mechanism demonstrated reliable and practical performance across the full frequency range, while broadband-noise injection enabled real-time tracking of the resonance during continuous tuning, avoiding the repeated cavity-characterization intervals required for a stepped scan. Over the 42-day campaign, we scanned 1 GHz; after dedicated rescans, the analyzed data cover 94\% of this band.

No significant candidate was found, and we set $95\%$ confidence-level limits on the kinetic mixing parameter $\varepsilon$, with average exclusion levels of \mbox{$\varepsilon_\mathrm{fix}\sim8.7\times10^{-13}$} and \mbox{$\varepsilon_\mathrm{rand}\sim2.1\times10^{-13}$} for the fixed and random polarization scenarios, respectively.

These results establish the tuning-by-opening method and the continuous resonance tracking as effective tools for wide-band searches with high-$Q$ superconducting cavities, including future axion searches with cavities designed to operate in multi-tesla magnetic fields. 

\paragraph{Acknowledgments.}
This work is supported by INFN (QUAX experiment).
We acknowledge technical support from E. Berto, A. Benato and M. Zago (INFN Padova) for the design and realization of the cavity tuning system. The contribution of M. Tessaro and F. Calaon (INFN Padova) to the experiment electronics and cryogenics, respectively, is gratefully acknowledged.
We thank M. Checchin, I. Gonin, S. Posen, O. Pronitchev and B. Tennis for their contributions to the design and fabrication of the cavity.

\bibliographystyle{apsrev4-2}
\bibliography{biblio}

\end{document}